\documentclass[aps, twocolumn, showpacs, preprintnumbers, amsmath, amssymb, prb]{revtex4-2}
\usepackage{multirow} 
\usepackage{tabularx}
\newcolumntype{Y}{>{\centering\arraybackslash}X}
\usepackage{tikz}
\usepackage{amsfonts}
\usepackage{amstext}
\usepackage{amsmath}
\usepackage{amssymb}
\usepackage{comment}
\usepackage{latexsym}
\usepackage{graphicx,epstopdf}
\usepackage{ulem}
\usepackage[colorlinks,linkcolor=blue,anchorcolor=blue,citecolor=blue]%
{hyperref}
\usepackage{times}
\usepackage{subfigure}
\usepackage{color}
\usepackage{dcolumn}
\usepackage{graphicx}
\usepackage{soul}
\usepackage{bbding}
\usepackage{xcolor}

\begin{document}

\title{Thermoelectric Transport and Fano Resonance in a Quantum Dot Coupled to Majorana Zero Modes}
\date{\today }
\author{Wei Wang$^{1}$}
\author{Zhen-Gang Zhu$^{1,2}$}
\email{zgzhu@ucas.ac.cn}
\author{Gang Su$^{3,2}$}
\email{gsu@ucas.ac.cn}
\affiliation{
$^{1}$ School of Electronic, Electrical and Communication Engineering, University of Chinese Academy of Sciences, Beijing 100049, China.\\
$^{2}$ School of Physical Sciences, University of Chinese Academy of Sciences, Beijing 100049, China. \\
$^{3}$  Institute of Theoretical Physics, Chinese Academy of Sciences, Beijing 100190, China.
 }

\begin{abstract}
We systematically investigate the charge and thermoelectric transport properties of a single-level quantum dot coupled to Majorana zero modes and a finite Kitaev chain using the nonequilibrium Green's function formalism. By comparing the effective Majorana model with the microscopic Kitaev chain model, we examine the effects of Majorana hybridization, magnetic flux phase, and quantum dot energy level on the conductance and Seebeck coefficient. We find that the coupling of quantum dot and Majorana zero modes gives rise to a pronounced low energy conductance antiresonance and anomalous Seebeck responses, while a finite coupling between the two MZMs introduces additional Fano interference structures. In the topologically nontrivial phase of the Kitaev chain, similar transport features emerge, whereas the topologically trivial phase exhibits relatively smooth resonance behavior. Furthermore, we demonstrate that shifting the quantum dot energy level modifies the conventional resonance position, while the Majorana related anomalous features remain concentrated near zero energy. When a finite coupling between the two Majorana zero modes is introduced, characteristic Fano interference structures emerge, with their resonance positions determined by the Majorana overlap energy and their lineshapes modulated by the magnetic flux phase. In particular, the phase dependent interference term proportional to $\cos(\phi/2)$ gives rise to a characteristic $4\pi$ periodic modulation of both the conductance and Seebeck coefficient. Our results demonstrate that magnetic flux provides an effective means of controlling Majorana induced quantum interference and thermoelectric transport. Moreover, the combined analysis of conductance and Seebeck coefficient offers complementary insights into Majorana related transport signatures and the topological properties of superconducting systems.

\end{abstract}

\maketitle

\section{INTRODUCTION}\label{SC1}
Majorana zero modes (MZMs) are zero energy quasiparticle excitations that are self conjugate under particle hole symmetry and exhibit non Abelian exchange statistics \cite{Majorana1937,Yu2023}. The one dimensional spinless $p$ wave superconducting chain introduced by Kitaev provides a model in which MZMs appear at the two ends of the chain in the topological phase \cite{Kitaev2001}. Majorana bound states have also been proposed in topological insulator superconductor interfaces and semiconductor superconductor nanowires \cite{Fu2008,Lutchyn2010,Oreg2010}, followed by experimental studies of zero energy states in hybrid superconducting systems \cite{Mourik2012,Wang2018,Zhu2020,Li2022,Liu2024}.

Electrical transport is commonly used to probe the low energy states of Majorana systems. A quantum dot (QD) provides a tunable resonant level that can be coupled to Majorana end states, allowing the Majorana induced modification of transport to be studied through conductance measurements \cite{Liu2011,Wu2012,Gong2014,Souto2025}.
When a QD is coupled to two Majorana modes, the two tunneling paths can interfere and produce asymmetric conductance structures \cite{Zeng2016}. These structures are related to Fano interference between coherent transport channels \cite{Luo2004}.
Coupled QD systems have also been used in experiments to realize minimal Kitaev chains and investigate their low energy states \cite{Dvir2023,Bordin2025,Haaf2025,Loo2026}.

Thermoelectric transport provides information on the energy dependence of transmission around the Fermi level.
In linear response, the Seebeck coefficient is determined by the particle hole asymmetry of the transmission within the thermal window and is therefore sensitive to changes in spectral weight across the Fermi energy.
Thermoelectric effects have been studied in QD interferometers \cite{Zheng2012,Lopez2014,RamosAndrade2016,Chi2024} and in QD coupled to topological superconductors \cite{Trocha2025,Mishra2024}.
Combining electrical and thermoelectric transport therefore provides more information on the Majorana modes and allows the conductance and thermoelectric spectrum with its particle hole asymmetry to be examined within the same framework.

In this work, we study charge and thermoelectric transport through a QD coupled to a finite Kitaev chain, denoted as QD-KC model, and a QD coupled to effective Majorana modes, denoted as QD-MZM model.
A magnetic flux controls the relative phase of coupling between QD and MZM.
We first compare the effective model with the microscopic finite Kitaev chain calculation in the topological and trivial regimes. The Seebeck coefficient is used to characterize the redistribution of transmission spectral weight around the Fermi level and its relation to the phase dependent interference. We then examine the effects of the magnetic flux phase and Majorana overlap on the Fano like conductance structure using QD-MZM model. Finally, we investigate the effect of the QD energy level on the conductance resonance position and the Majorana related anomalous features near zero energy.

\begin{figure}[tb]
	\centering
	\includegraphics[width=0.45\textwidth]{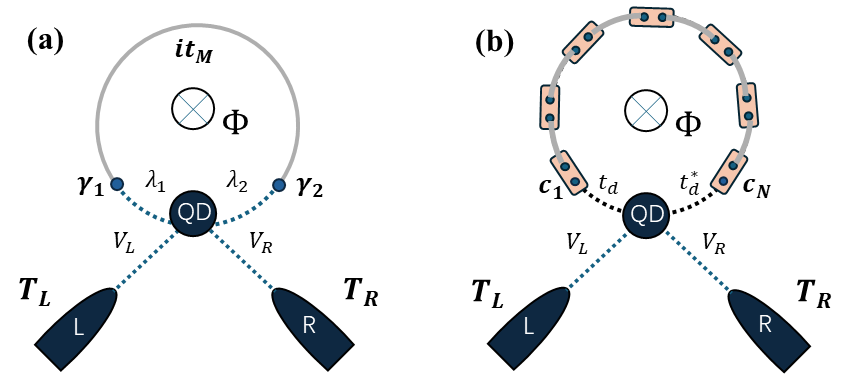}
	\caption{Schematic configurations of the two mesoscopic hybrid systems: (a) QD-MZM model and (b) QD-KC model. The QD is connected to the left (L) and right (R) normal-metal electrodes with tunneling amplitudes $V_L$ and $V_R$, respectively. In (a), $\lambda_1$ and $\lambda_2$ denote the coupling between QD and MZM amplitudes. In (b), $t_d$ and $t_d^*$ represent the tunneling amplitudes between the QD and the two end sites of the Kitaev chain. A magnetic flux $\Phi$ threads the ring and modulates the relative phase between the coupling amplitudes.}
	\label{Fig1}
\end{figure}

\section{MODEL AND METHODS}\label{SC2}
Fig. \ref{Fig1} illustrates the schematic configurations of the two mesoscopic hybrid systems considered in this work. Both systems consist of a single level QD coupled to two normal metal electrodes, labeled L and R, with tunneling amplitudes $V_L$ and $V_R$, respectively. The electrode temperatures are denoted by $T_L$ and $T_R$.

The total Hamiltonian may be written as
\begin{equation}
	H=H_{\text{leads}}+H_{\text{C}}+H_{\text{T}},
	\label{Eq1}
\end{equation}
where $H_{\text {leads}}$ describes the normal electrodes, $H_{\text{C}}$ is the Hamiltonian of the central region, and $H_{\text{T}}$ describes the tunneling between the electrodes and the QD.
The electrodes are modeled as noninteracting normal reservoirs,
\begin{equation}
	H_{\text {leads}}=\sum_{k,\alpha=\text{L,R}}\varepsilon_{k\alpha}c_{k\alpha}^{\dagger}c_{k\alpha},
	\label{Eq2}
\end{equation}
where $c_{k\alpha}^{\dagger}$ $(c_{k\alpha})$ creates (annihilates) an electron with momentum (k) and energy $\varepsilon_{k\alpha}$ in electrode $\alpha$.
The tunneling Hamiltonian between the QD and the electrodes is
\begin{equation}
	H_{\rm T}=\sum_{k,\alpha=\text{L,R}}\left(v_{k\alpha}c_{k\alpha}^{\dagger}d+v_{k\alpha}^{*}d^{\dagger}c_{k\alpha}\right).
	\label{Eq3}
\end{equation}
Within the wide band approximation, the corresponding level broadening is
\begin{equation}
	\Gamma_{\alpha}=2\pi\rho_{\alpha}|v_{\alpha}|^{2}, \qquad \Gamma=\Gamma_{\text {L}}+\Gamma_{\text {R}},
	\label{Eq4}
\end{equation}
where $\rho_\alpha$ is the density of states of electrode $\alpha$, and $\Gamma_{\text {L}}=\Gamma_{\text {R}}=\Gamma/2$, is assumed.

\subsection{Effective Majorana Model Hamiltonian}
As shown in Fig. \ref{Fig1}(a), the QD is directly coupled to two Majorana zero modes, $\gamma_1$ and $\gamma_2$, with coupling $\lambda_1$ and $\lambda_2$, respectively, forming the QD-MZM model. A magnetic flux $\Phi$ threading the ring modulates the relative phase between the two coupling amplitudes. The Hamiltonian of the central region is given by
\begin{equation}
	H_{\text{C}}^{\text{MZM}} = H_{\text{QD}} + H_{\text{M}} + H_{\text{DM}},
	\label{Eq5}
\end{equation}
The QD is modeled as a noninteracting single-level system
\begin{equation}
	H_{\text{QD}}=\varepsilon_d d^{\dagger}d,
	\label{Eq6}
\end{equation}	
where $d^\dagger$ ($d$) is the creation (annihilation) operator for an electron on the QD, and $\varepsilon_d$ denotes the QD energy level.
The overlap between the two Majorana wave functions produces an energy splitting described by
\begin{equation}
	H_{\text{M}} = it_{\text{M}} \gamma_1 \gamma_2,
	\label{Eq7}
\end{equation}
where $t_{\text{ M}}$ is the overlap energy (splitting energy) between the two MZMs. To facilitate calculations, we introduce conventional Dirac fermion operators $f$ and $f^\dagger$, expressing the Majorana operators as
\begin{equation}
	\gamma_1 = \frac{f^{\dagger} + f}{\sqrt{2}}, \quad \gamma_2 = \frac{i(f^{\dagger} - f)}{\sqrt{2}}.
	\label{Eq8}
\end{equation}
Substituting these into $H_M$, the effective Hamiltonian in terms of conventional Dirac fermions is obtained
\begin{equation}
	H_{\text{M}} = t_{\text{ M}} \left(f^{\dagger}f - \frac{1}{2}\right).
	\label{Eq9}
\end{equation}

The tunneling Hamiltonian describing the coupling of QD and MZMs is written as
\begin{equation}
	H_{\text{DM}} = \left(\lambda_1^{*}d^{\dagger}\gamma_1 - \lambda_1 d\gamma_1 + i\lambda_2^{*}d^{\dagger}\gamma_2 + i\lambda_2 d\gamma_2\right),
	\label{Eq10}
\end{equation}
with the coupling parameters $\lambda_1=\left| \lambda_1\right| e^{i\phi/4}$ and $\lambda_2=\left| \lambda_2\right| e^{-i\phi/4}$, where $\left| \lambda_1\right|$ and $\left| \lambda_2\right|$ represent the coupling strengths between the QD and the left and right MZMs, respectively. $\phi=\Phi/\Phi_0$ with $\Phi_0=h/(2e)$ is the phase factor from the threading magnetic flux.

Substituting the fermionic representations of $\gamma_1$ and $\gamma_2$ into the above equation and expanding, we obtain
\begin{equation}
	\begin{aligned}
		H_{\text{DM}} = & \frac{1}{\sqrt{2}} \Big[ (\lambda_1^{*} - \lambda_2^{*})d^{\dagger}f^{\dagger} + (\lambda_1 - \lambda_2)fd \\
		+ &(\lambda_1^{*} + \lambda_2^{*})d^{\dagger}f + (\lambda_1 + \lambda_2)f^{\dagger}d \Big].
		\label{Eq11}
	\end{aligned}
\end{equation}

\subsection{Microscopic Kitaev Chain Model Hamiltonian}
As shown in Fig. \ref{Fig1}(b), the superconducting sector is described by a finite spinless $p$ wave Kitaev chain, forming the QD-KC model. The QD is coupled to the two end sites of the chain, represented by the fermionic annihilation operators $c_1$ and $c_N$, with tunneling amplitudes $t_d$ and $t_d^*$, respectively. The Hamiltonian of the central region is given by
\begin{equation}
	H_{\text C}^{\mathrm KC}=H_{\mathrm K}+H_{\mathrm{QD}}+H_{\mathrm {dK}}.
	\label{Eq12}
\end{equation}
The finite Kitaev chain is described by
\begin{eqnarray}
H_{\text{ K}} & = & -\mu_{\text {K}}\sum_{j=1}^{N} \left( c_j^\dagger c_j-\frac{1}{2} \right) -t\sum_{j=1}^{N-1} \left( c_j^\dagger c_{j+1}+{\text {H.c.}} \right) \notag\\
		& + & \Delta\sum_{j=1}^{N-1} \left( c_jc_{j+1}+{\text {H.c.}} \right),
		\label{Eq13}
\end{eqnarray}
where $c_j^\dagger$ ($c_j$) creates (annihilates) a spinless fermion at site $j$, $t$ is the nearest-neighbor hopping amplitude, $\Delta$ is the $p$ wave pairing amplitude, $\mu_{\text {K}}$ is the chemical potential of the Kitaev chain, and $N$ is the number of lattice sites. For an infinitely long chain, the system is in the topologically nontrivial phase for $ |\mu_{\text {K}}|<2|t|$, where exponentially localized MZMs appear at the two ends of the chain. For $ |\mu_{\text {K}}|>2|t|$, the system is topologically trivial, and no zero energy Majorana end modes are present.
The QD is coupled to the two end sites of the chain, the microscopic coupling can be written as
\begin{equation}
	H_{\text{dK}} = t_d  (d^\dagger c_1+c_N^\dagger d)+t_d^*(c_1^\dagger d+d^\dagger c_N ),
	\label{Eq14}
\end{equation}
where $t_d=\left| t_d \right| e^{i\phi/4}$ denotes the tunneling amplitude.

\subsection{Nonequilibrium Green function formalism and Seebeck coefficient}
To investigate the coherent transport properties through the QD coupled to MZMs, we adopt the nonequilibrium Green's function (NEGF) formalism combined with the Landauer-B\"{u}ttiker approach.

In the steady state regime and under the wide-band limit, the charge current $I$ driven by a small bias voltage $\Delta V$ and a temperature difference $\Delta T$ across the left ($L$) and right ($R$) leads can be succinctly cast into the Landauer-Meir-Wingreen form \cite{Haug2008,Zeng2016,Lim2012}
\begin{equation}
	I = -\frac{2e}{h} \int d\omega \, [f_L(\omega) - f_R(\omega)] \, \mathcal{T}(\omega),
	\label{Eq15}
\end{equation}
where $f_\alpha(\omega)=\left[\exp\left(\frac{\omega-\mu_\alpha}{k_B T_\alpha}\right)+ 1\right]^{-1}$ denotes the Fermi Dirac distribution function of lead $\alpha$ ($\alpha = L, R$), with chemical potential $\mu_\alpha$ and temperature $T_\alpha$.
%
$\mathcal{T}(\omega)$ represents the energy-dependent transmission coefficient and is intrinsically governed by the local spectral function $A_d(\omega) = -\frac{1}{\pi} \text{Im}[G^r_{d,d^\dagger}(\omega)]$ of the QD.
For symmetric tunneling with the leads ($\Gamma_{\text {L}} = \Gamma_{\text {R}} = \Gamma/2$, where $\Gamma = \Gamma_{\text {L}} + \Gamma_{\text {R}}$), the elastic transmission function reduces to

\begin{equation}
	\mathcal{T}(\omega) = \frac{\Gamma_{\text {L}}\Gamma_{\text {R}}}{\Gamma_{\text {L}}+\Gamma_{\text {R}}} \text{Im}\left[ G^r_{d,d^\dagger}(\omega) \right].
	\label{Eq16}
\end{equation}
Substituting the retarded Green's function
\begin{equation}
	G^r_{d,d^\dagger}(\omega) = \left[ \omega - \varepsilon_d + i \Gamma/2 - A(\omega) - B(\omega) \right]^{-1},
	\label{Eq17}
\end{equation}
where
\begin{equation}
	A(\omega) = K \left( \vert{}\lambda_1\vert{}^2 + \vert{}\lambda_2\vert{}^2 + \frac{2t_{\text{M}}}{\omega}\vert{}\lambda_1\vert{}\vert{}\lambda_2\vert{}\cos\frac{\phi}{2} \right),\notag
\end{equation}
{\footnotesize
	\begin{equation}
		B(\omega) = \frac{K^2 \left( \vert{}\lambda_1\vert{}^4 + \vert{}\lambda_2\vert{}^4 - 2\vert{}\lambda_1\vert{}^2\vert{}\lambda_2\vert{}^2\cos\phi \right)}{\omega + \varepsilon_d + i\frac{\Gamma}{2} - K\left( \vert{}\lambda_1\vert{}^2 + \vert{}\lambda_2\vert{}^2 - \frac{2t_{\text{M}}}{\omega}\vert{}\lambda_1\vert{}\vert{}\lambda_2\vert{}\cos\frac{\phi}{2} \right)},\notag
	\end{equation}}
with $K=\frac{\omega}{\omega^2-t_{\text{M}}^2}$(see Appendix \ref{AppendixA} for details), the zero temperature conductance is found to be
\begin{equation}
	G=-\frac{2e^2}{h}\mathcal{T}(\omega).
	\label{Eq18}
\end{equation}

In the linear response regime under infinitesimal bias voltage $\Delta V = V_L - V_R$ and temperature difference $\Delta T = T_L - T_R$, the expansion of the Fermi distributions allows the charge current to be expressed as
\begin{equation}
	I = e^2 L_0 \Delta V - \frac{e}{T} L_1 \Delta T,
	\label{Eq19}
\end{equation}
where $L_n$ ($n = 0, 1, 2$) denote the thermodynamic kinetic integrals defined by
\begin{equation}
	L_n = \frac{1}{h} \int_{-\infty}^{+\infty} d\omega \, (\omega - \mu)^n \left( -\frac{\partial f(\omega, T)}{\partial \omega} \right) \mathcal{T}(\omega),
	\label{Eq20}
\end{equation}
where $f(\omega, T) = \left[ \exp\left(\frac{\omega - \mu}{k_B T}\right) + 1 \right]^{-1}$ is the equilibrium Fermi-Dirac distribution at chemical potential $\mu$. The derivative term $-\frac{\partial f}{\partial \omega} = \frac{1}{4 k_B T} \text{sech}^2\left( \frac{\omega - \mu}{2 k_B T} \right)$ acts as a thermal window function, sharply peaked around the Fermi level $\omega = \mu$ at low temperatures.

By setting the open-circuit condition ($I = 0$), the Seebeck coefficient (thermopower) $S$ is directly defined as the induced voltage per unit temperature gradient
\begin{equation}
S = -\frac{\Delta V}{\Delta T} = -\frac{1}{eT} \frac{L_1}{L_0}.
\label{Eq21}
\end{equation}

\section{RESULTS AND DISCUSSION}\label{SC3}
\subsection{ Thermoelectric fingerprints of Majorana end states}
\begin{figure}[tb]
	\centering
	\includegraphics[width=0.45\textwidth]{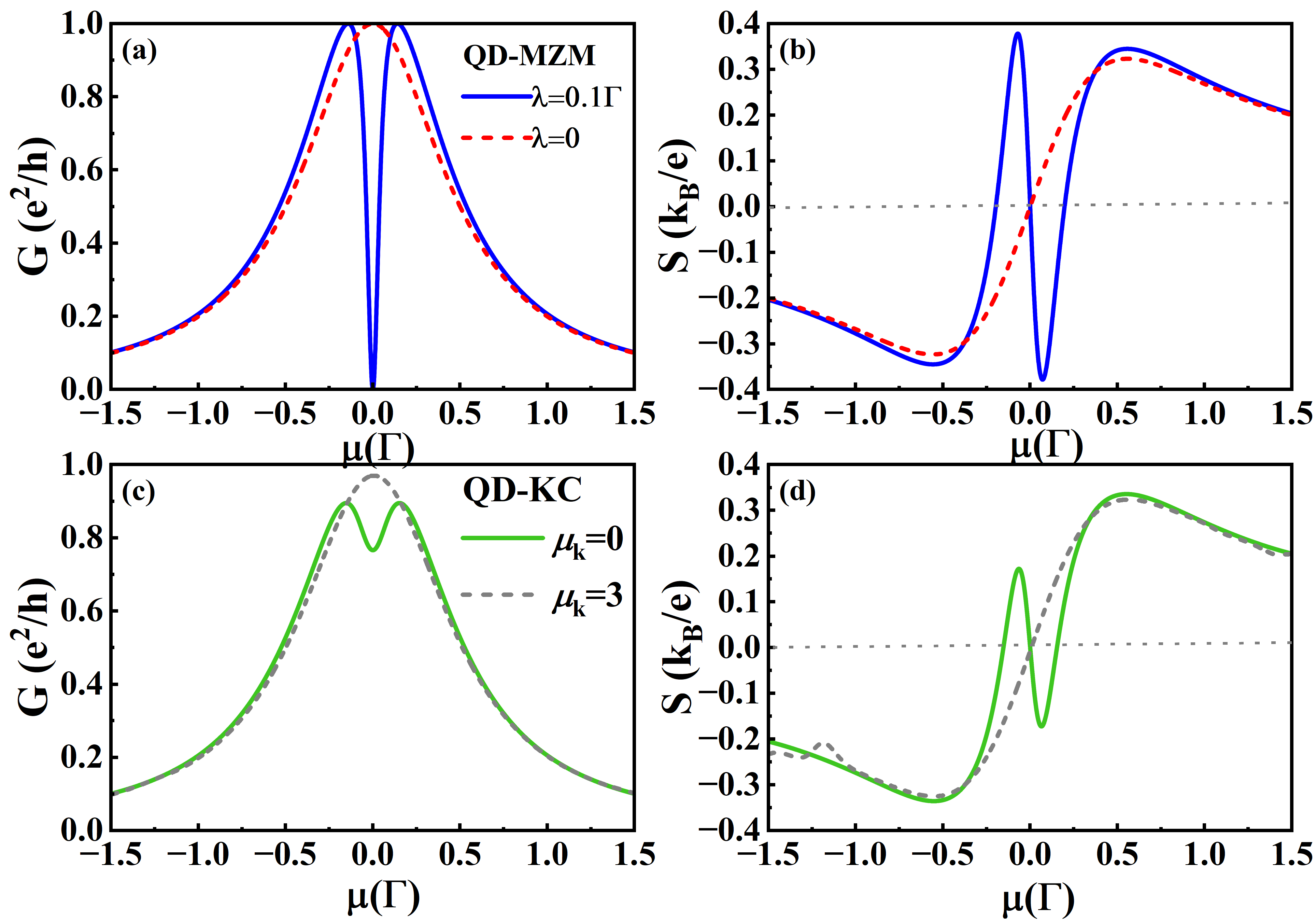}
	\caption{Conductance $G$ and Seebeck coefficient $S$ as functions of the chemical potential $\mu$ at $k_BT=0.05\Gamma$ for a QD coupled to MZMs or a Kitaev chain. (a) Conductance and (b) Seebeck coefficient for the QD-MZM model with $t_{\text{M}}=0$ and $\varepsilon_d=0$. The blue solid and red dashed lines correspond to $\lambda=0.1\Gamma$ and $\lambda=0$, respectively. (c) Conductance and (d) Seebeck coefficient for the QD-KC model with $t=\Delta=\Gamma$ and $\left|t_d\right| =0.1\Gamma$. The green solid and gray dashed lines represent the topologically nontrivial ($\mu_{\rm K}=0$) and trivial ($\mu_{\rm K}=3\Gamma$) phases, respectively. The number of the lattice sites $N=20$.}
	\label{Fig2}
\end{figure}

Fig. \ref{Fig2} shows the conductance $G$ and Seebeck coefficient $S$ as functions of the chemical potential $\mu$ for QD-MZM model and QD-KC model, respectively.
We first consider a QD directly coupled to MZMs, as shown in Figs. \ref{Fig2}(a) and (b).
The QD energy level is set to $\varepsilon_d=0$, the coupling between the two MZMs is fixed at $t_{\text{M}}=0$, and the coupling between QD and MZM is chosen as $\lambda_1=\lambda_2=\lambda=0.1\Gamma$.
For comparison, we also present the results in the absence of the coupling between QD and MZM ($\lambda=0$).

As shown in Fig. \ref{Fig2}(a), when $\lambda=0$ (red dashed line), the conductance exhibits a typical single peak resonance, reaching its maximum value of $e^2/h$ at $\mu=0$.
When  $\lambda=0.1\Gamma$ (blue solid line), the original resonant peak evolves into two symmetrically distributed peaks. A pronounced antiresonance develops at $\mu=0$, leading to a strong suppression of the conductance.
This behavior is closely related to the vanishing coupling between two MZMs, i.e. $t_{\text{M}}=0$, in which the MZMs remain at zero energy without inducing energy splitting between them.
Under this condition, the coherent coupling between QD and MZMs modifies the electron transmission characteristics, giving rise to an antiresonance at zero chemical potential.
As the chemical potential moves away from zero, the conductance gradually grows and approaches the conductance of the uncoupled QD.

Fig. \ref{Fig2}(b) illustrates the thermoelectric transport properties in the presence of MZMs. Without the coupling between QD and MZM (i.e. $\lambda=0$, red dashed line),
the Seebeck coefficient varies smoothly with the chemical potential, taking negative values for $\mu<0$ and positive values for $\mu>0$, with a sign reversal at $\mu=0$.
For $\lambda\neq 0$ (blue solid line), two pronounced thermopower peaks of opposite signs emerge on either side of $\mu=0$, with a positive peak at negative $\mu$ and a negative peak at positive $\mu$.
According to linear response theory, the Seebeck coefficient is closely related to the energy dependence of the electron transmission near the Fermi level.
For $t_{\text{M}}=0$ (two MZMs have no effective coupling, and remain at zero energy mode), the coupling between QD and MZM determines the transmission spectrum near zero energy.
As the chemical potential passes through the antiresonance region (the region around $\mu=0$ in Fig. \ref{Fig2}(a) for blue solid line), the product of heat factor $\omega-\mu$ and the $\omega$ derivative of the Fermi-Dirac distribution function leads to an antisymmetric profile of $S$ with respect to $\mu=0$ and a conventional sign change. 
%
%
It is instructive to look at some analytical formulas around such a limiting case.
For $\varepsilon_d=t_{\text{M}}=0$, $|\lambda_1|=|\lambda_2|=\lambda$, $\phi=0$, and $\Gamma_{\text {L}}=\Gamma_{\text {R}}=\Gamma/2$, the retarded Green's function reduces to
$G^r_{d,d^\dagger}(\omega)=\left[\omega-\frac{2\lambda^2}{\omega}+i\frac{\Gamma}{2}\right]^{-1}$, yielding an even transmission, $\mathcal T(-\omega)=\mathcal T(\omega)$.
At low temperature, from Mott relation, $S\simeq-\frac{\pi^2 k_B^2T}{3e}\left.\frac{\partial\ln\mathcal T(\omega)}{\partial_\omega}\right|_{\omega=\mu}$.
This relation accounts for the even and odd profile of $G$ and $S$ with respect to $\mu=0$ in this special case.
It also implies three zeros of $S$. Apart from the zero at $\mu=0$, there are two at finite $\mu$ with one positive and one negative denoted by $\mu^{\pm}_{0}$.
In the low temperature limit, the two side zeros coincide with the conductance maxima, yielding $\mu_0^{\pm}=\pm\sqrt{2}\lambda$. The central zero has a different origin: particle hole symmetry enforces $L_1=0$ at $\mu=0$, where the electron-like and hole-like thermoelectric contributions exactly cancel.
For $\lambda=0.1\Gamma$ and zero temperature, we have $|\mu_0^{\pm}|\simeq0.141\Gamma$. At finite temperature $k_{B}T=0.05\Gamma$, thermal broadening shifts the side zeros to $|\mu_0^{\pm}|\simeq0.19\Gamma$, while the central zero remains pinned at $\mu=0$.
These three zeros separate regions of alternating positive and negative thermopower in Fig. \ref{Fig2}(b), revealing successive crossovers between electron-like and hole-like dominated thermoelectric transport.

To examine the connection between these transport features and the topological properties of the system, we consider QD-KC model, as shown in Figs. \ref{Fig2}(c) and (d).
The hopping amplitude and superconducting pairing strength are set to $t=\Delta=\Gamma$, with the coupling between QD and KC fixed at $|t_d|=0.1\Gamma$.
For $\mu_{\rm K}=0$, the Kitaev chain is in the topologically nontrivial phase, with MZMs localized at its two ends, whereas for $\mu_{\rm K}=3\Gamma$, the chain is in the topologically trivial phase.
As shown in Fig. \ref{Fig2}(c), the conductance exhibits a single resonance peak in the trivial phase (gray dashed line).
In the nontrivial phase (green solid line), however, a pronounced dip develops near $\mu=0$, splitting the resonance into two peaks.
This low energy suppression arises from the coupling of QD and MZMs localized at the ends of the Kitaev chain. Although the conductance is only partially suppressed compared with the complete antiresonance in Fig. \ref{Fig2}(a), the characteristic double peak structure remains.

The distinction between the two phases (topological and trivial phase of the Kitaev chain) is also evident in the Seebeck coefficient [Fig. \ref{Fig2}(d)].
While $S$ varies smoothly with $\mu$ in the trivial phase (gray dashed line), two additional peaks of opposite signs emerge on either side of $\mu=0$ in the nontrivial phase (green solid line), resembling those in Fig. \ref{Fig2}(b).
The positive peak indicates dominant hole-like thermoelectric contributions, whereas the negative peak reflects electron-like dominance.
Thus, while the conductance dip reveals the suppression of low energy (close to $\mu=0$) transmission, the additional sign reversals of $S$ show how the Majorana end states alter the balance between electron-like and hole-like contributions within the thermal window.
Despite quantitative differences in the conductance suppression and thermopower amplitudes, both the effective QD-MZM model and the microscopic QD-KC model capture qualitatively similar Majorana induced modifications of charge and thermoelectric transport.
In particular, the sign structure of $S$ reveals the associated electron-hole asymmetry, which cannot be directly resolved from the conductance spectrum alone.

\begin{figure}[tb]
	\centering
	\includegraphics[width=0.45\textwidth]{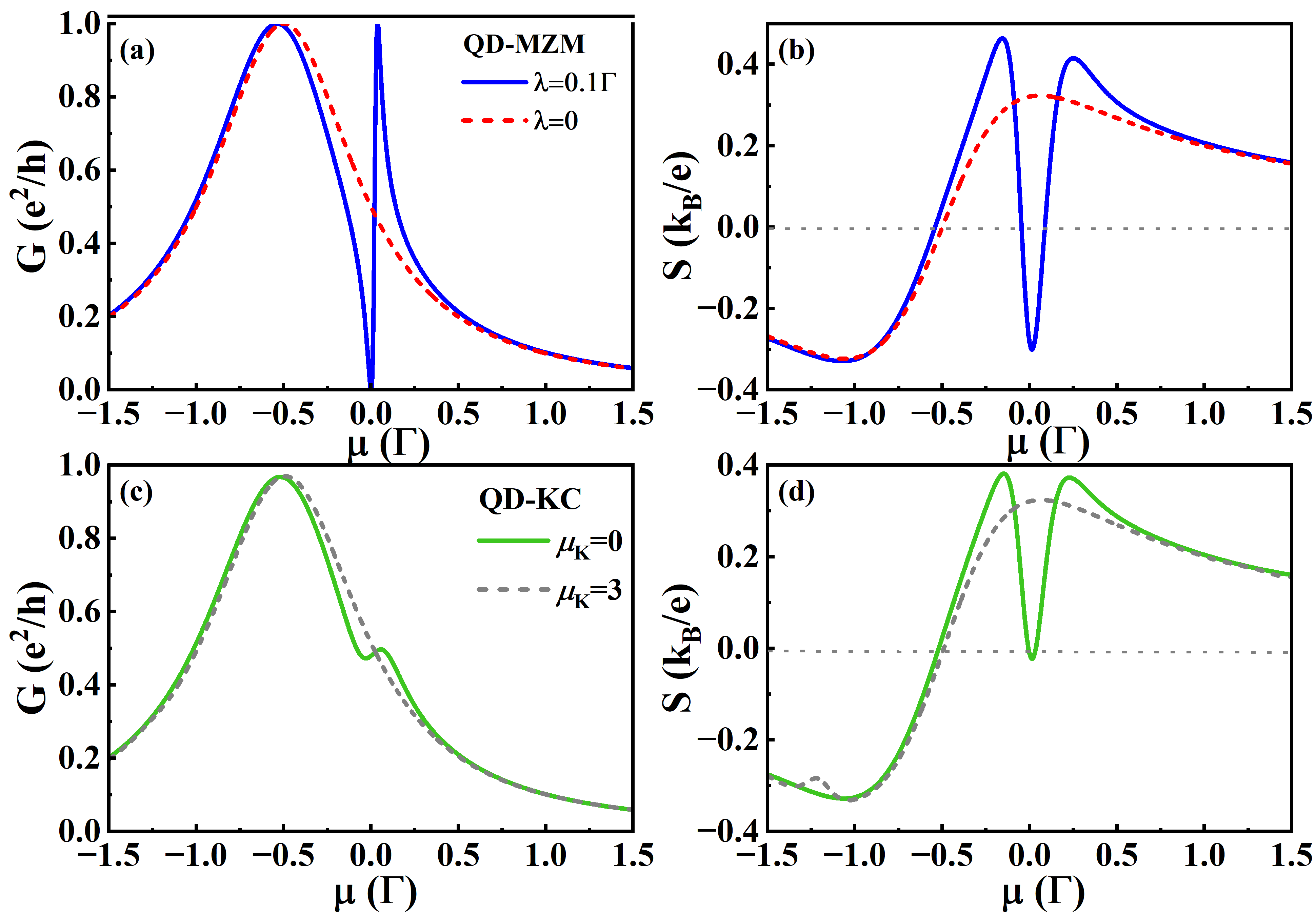}
	\caption{Conductance (G) and Seebeck coefficient (S) as functions of the chemical potential $\mu$ for a QD coupled to MZMs and a Kitaev chain, with the QD energy level fixed at $\varepsilon_d=-0.5\Gamma$, $k_BT=0.05\Gamma$. (a) Conductance and (b) Seebeck coefficient for the QD-MZM model with $t_{\text{M}}=0$. The blue solid and red dashed lines correspond to $\lambda=0.1\Gamma$ and $\lambda=0$, respectively. (c) Conductance and (d) Seebeck coefficient for the QD-KC model with $t=\Delta=\Gamma$ and $\left| t_d\right| =0.1\Gamma$. The green solid and gray dashed lines represent the topologically nontrivial ($\mu_{\rm K}=0$) and trivial ($\mu_{\rm K}=3\Gamma$) phases, respectively. All other parameters are the same as those in Fig. \ref{Fig2}.}
	\label{Fig3}
\end{figure}

To further investigate the influence of the QD energy level on the charge and thermoelectric transport, we shift the QD energy level to $\varepsilon_d=-0.5\Gamma$, while keeping the other parameters identical to those in Fig. \ref{Fig2}.
Figs. \ref{Fig3}(a) and (b) show the conductance and Seebeck coefficient, respectively, as functions of the chemical potential $\mu$ for the QD-MZM model.
As shown in Fig. \ref{Fig3}(a), in the absence of the coupling between QD and MZMs ($\lambda=0$, red dashed line), the conductance exhibits a single resonance peak at $\mu=-0.5\Gamma$, corresponding to the QD energy level.
For $\lambda=0.1\Gamma$ (blue solid line), a sharp antiresonance dip appears at $\mu=0$, while the conventional resonance remains near the shifted QD level $\mu=-0.5\Gamma$.
This behavior indicates that shifting the QD energy level changes the position of the conventional resonance, whereas the MZM induced antiresonance remains pinned at zero chemical potential.
For $t_{\text{M}}=0$, the two MZMs remain at zero energy without energy splitting, and their coupling to the QD modifies the electron transmission near $\mu=0$, giving rise to the observed antiresonance.
The two structures therefore have different energy origins: the broad resonance follows $\varepsilon_d$, whereas the Majorana induced antiresonance remains pinned near zero energy.

Fig. \ref{Fig3}(b) shows how the thermoelectric response evolves in contrast to conductance.
In the absence of coupling between QD and MZM ($\lambda=0$, red dashed line), the sign reversal of $S$ shifts to approximately $\mu=-0.5\Gamma$, corresponding to the QD energy level.
For $\lambda=0.1\Gamma$ (blue solid line), an additional positive peak appears at negative chemical potential, followed by a sharp negative peak near zero energy and another positive peak at positive chemical potential.
The negative peak marks a narrow region dominated by electron-like thermoelectric contributions, while the neighboring positive peaks indicate hole-like dominance.
Unlike the antisymmetric response in Fig. \ref{Fig2}(b), the thermopower is now asymmetric about $\mu=0$.
The shifted QD level changes the background particle-hole asymmetry, which modifies the relative strength of the thermopower peaks without removing the Majorana related low energy structure.

The QD-KC model shows a similar separation between conventional and Majorana related transport features.
In Fig. \ref{Fig3}(c), the conductance exhibits a single resonance peak near $\mu=-0.5\Gamma$ in the topologically trivial phase (gray dashed line).
In contrast, in the topologically nontrivial phase (green solid line), a local conductance dip emerges near $\mu=0$, accompanied by a small additional peak at positive $\mu$.
This behavior is associated with the MZMs localized at the ends of the topologically nontrivial Kitaev chain, whose coupling to the QD modifies the electron transmission and suppresses the conductance near zero chemical potential.
Unlike the pronounced conductance dip observed in the QD-MZM model in Fig. \ref{Fig3}(a), the conductance in the QD-KC model is only partially suppressed, indicating a difference in the antiresonance depth between the two models.

Fig. \ref{Fig3}(d) shows the Seebeck coefficient in the topologically trivial and nontrivial phases of the Kitaev chain.
In the topologically trivial phase (gray dashed line), the Seebeck coefficient varies smoothly with the chemical potential and changes sign near $\mu=-0.5\Gamma$.
In contrast, in the topologically nontrivial phase (green solid line), a pronounced dip emerges near $\mu=0$, accompanied by two enhanced positive thermopower peaks on either side.
These features resemble the anomalous thermoelectric response observed in the QD-MZM model in Fig. \ref{Fig3}(b), indicating that the MZMs localized at the ends of the topologically nontrivial Kitaev chain also modify the electron transmission and affect the thermoelectric response.

Comparing Figs. \ref{Fig2} and \ref{Fig3}, shifting the QD level moves the conventional resonance while leaving the Majorana related structures near zero energy.
The conductance distinguishes these energy scales through their resonance positions.
The Seebeck coefficient provides further information: its sign and asymmetry change as the QD resonance moves relative to the Majorana induced structure, revealing how electron-like and hole-like contributions compete within the thermal window. 

\subsection{Flux controlled Majorana Fano interference}
\begin{figure}[tb]
	\centering
	\includegraphics[width=0.45\textwidth]{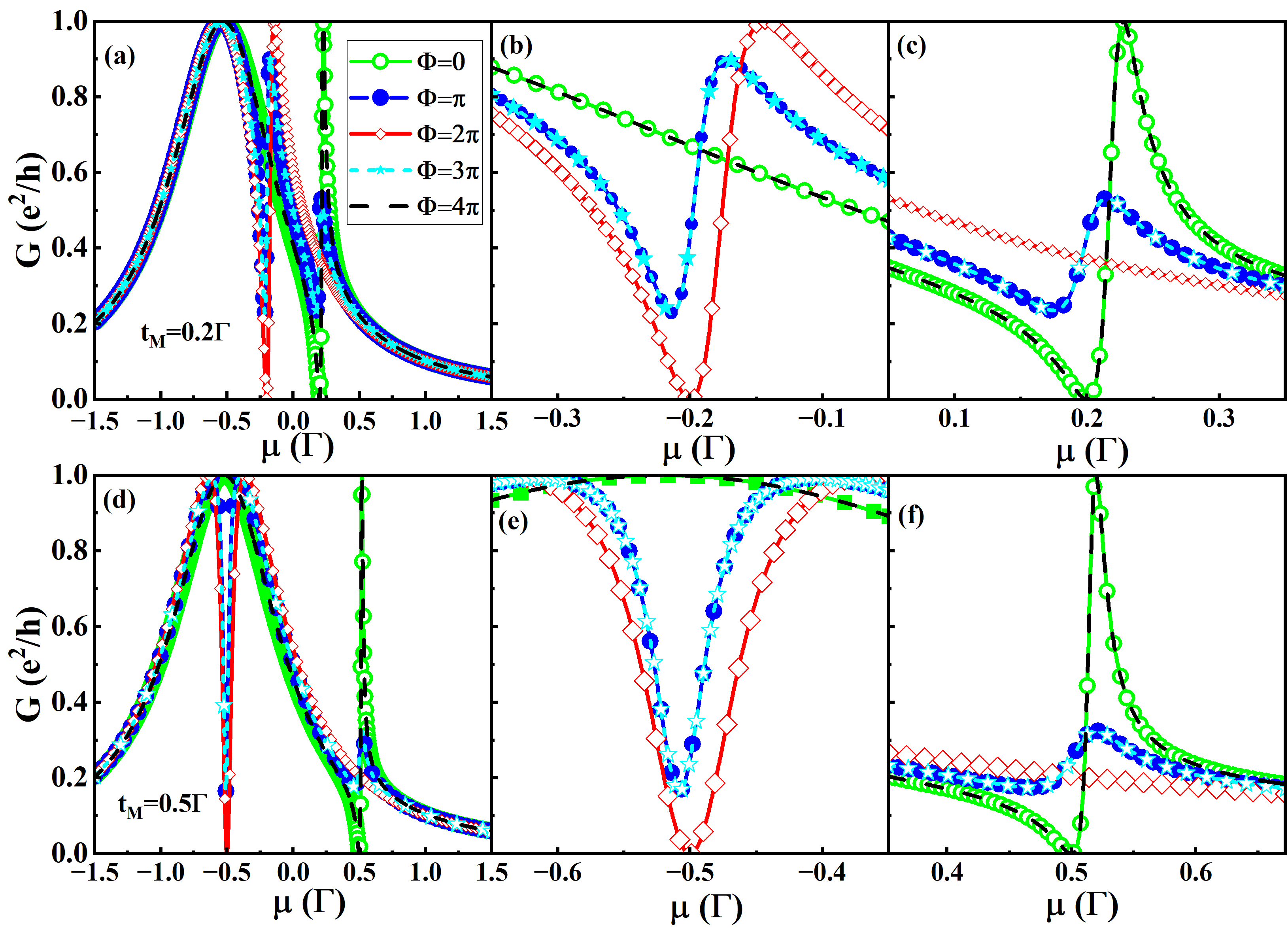}
	\caption{The conductance $G$ as a function of the chemical potential $\mu$ in the QD-MZM model for different flux phases $\phi=0,\pi,2\pi,3\pi,$ and $4\pi$. (a) Conductance spectra for $t_{\text{M}}=0.2\Gamma$, with (b) and (c) showing enlarged views of the Fano interference features near $\mu=-0.2\Gamma$ and $\mu=0.2\Gamma$, respectively. (d) Conductance spectra for $t_{\text{M}}=0.5\Gamma$, with (e) and (f) showing the corresponding enlarged views near $\mu=-0.5\Gamma$ and $\mu=0.5\Gamma$, respectively. The other parameters are fixed at $\varepsilon_d=-0.5\Gamma$ and $\lambda=0.1\Gamma$.
	}
	\label{Fig4}
\end{figure}

We now consider finite coupling between the two MZMs and examine the influence of magnetic flux on the interference structures.
Fig. \ref{Fig4} shows the conductance for different phases $\phi=0,\pi,2\pi,3\pi$ and $4\pi$, with $\varepsilon_d=-0.5\Gamma$ and $\lambda=0.1\Gamma$. Two coupling energies, $t_{\text{M}}=0.2\Gamma$ and $t_{\text{M}}=0.5\Gamma$, are considered.
For $t_{\text{M}}=0.2\Gamma$, Fig. \ref{Fig4}(a) shows a broad conductance resonance near $\mu=-0.5\Gamma$, which is nearly independent of the magnetic flux phase.
The narrow interference structures near $\mu=\pm0.2\Gamma$, however, vary strongly with $\phi$, as shown in Figs. \ref{Fig4}(b) and (c).
At $\phi=0$, the conductance vanishes near $\mu=0.2\Gamma$, accompanied by a sharp resonance peak on the higher energy side.
As $\phi$ increases to $\pi$, the positive-energy antiresonance becomes shallower, while an additional interference structure develops near negative chemical potential.
At $\phi=2\pi$, the complete antiresonance shifts to $\mu=-0.2\Gamma$.
The initial spectrum is recovered at $4\pi$.

Increasing the coupling energy between the two MZMs to $t_{\text{M}}=0.5\Gamma$ shifts the interference structures around at $\mu=\pm0.2\Gamma$ for $t_{\text{M}}=0.2\Gamma$ to $\mu=\pm0.5\Gamma$, as shown in Figs. \ref{Fig4}(d)-(f). 
The broad QD resonance remains near $-0.5\Gamma$, where it overlaps with the negative energy interference structure (the antiresonant dip at $\mu=-0.5\Gamma$). 
A complete antiresonance occurs at $\mu=-0.5\Gamma$ for $\phi=2\pi$, whereas the conductance vanishes near $\mu=0.5\Gamma$ for $\phi=0$ and $4\pi$.
At intermediate phases, the interference structures become shallower and develop asymmetric peak dip profiles.
The characteristic energies are therefore set by $t_{\text{M}}$, while the magnetic flux phase controls the Fano lineshapes.

This phase dependence originates from the interference between the two paths connecting the QD and MZMs.
The Majorana induced self energy contains a cross-interference term proportional to $\cos(\phi/2)$, which changes sign between $\phi=0$ and $2\pi$.
At $\phi=4\pi$, the interference term returns to its initial value.

Near the resonance, the phase dependence can also be characterized by the Fano asymmetry parameter, $q(\phi)=\frac{q_0\cos(\phi/2)}{1+\xi\cos(\phi/2)}$, where $q_0=\frac{2Kt_{\text{M}}\lambda_{12}}{\tilde{\varepsilon}_d\sqrt{\Gamma}}$, $\lambda_{12}=|\lambda_1||\lambda_2|$, $\xi=\frac{2Kt_{\text{M}}\lambda_{12}}{\tilde{\varepsilon}_d^2}$, $\tilde{\varepsilon}_d=\varepsilon_d+K(|\lambda_1|^2+|\lambda_2|^2)$ (see Appendix \ref{Appendix B} for details).
%
$q_0$ characterizes the overall scale of the Fano asymmetry, while $\xi$ describes the phase dependent renormalization of the resonant contribution.
In the weak renormalization limit, $|\xi|\ll1$, the Fano parameter approximately follows $q(\phi)\simeq q_0\cos(\phi/2)$, indicating that the Fano lineshape can be continuously modulated by the magnetic flux phase.
As $\phi$ increases from $0$ to $2\pi$, the Fano parameter changes sign, reflecting a reversal of the interference asymmetry.
At $\phi=\pi$, the Fano parameter vanishes, corresponding to a symmetric Fano profile within the standard Fano description.
Upon further increasing $\phi$ to $4\pi$, the Fano parameter returns to its initial value, consistent with the periodic evolution of the interference structures observed in the numerical conductance spectra.

\begin{figure}[tb]
	\centering
	\includegraphics[width=0.45\textwidth]{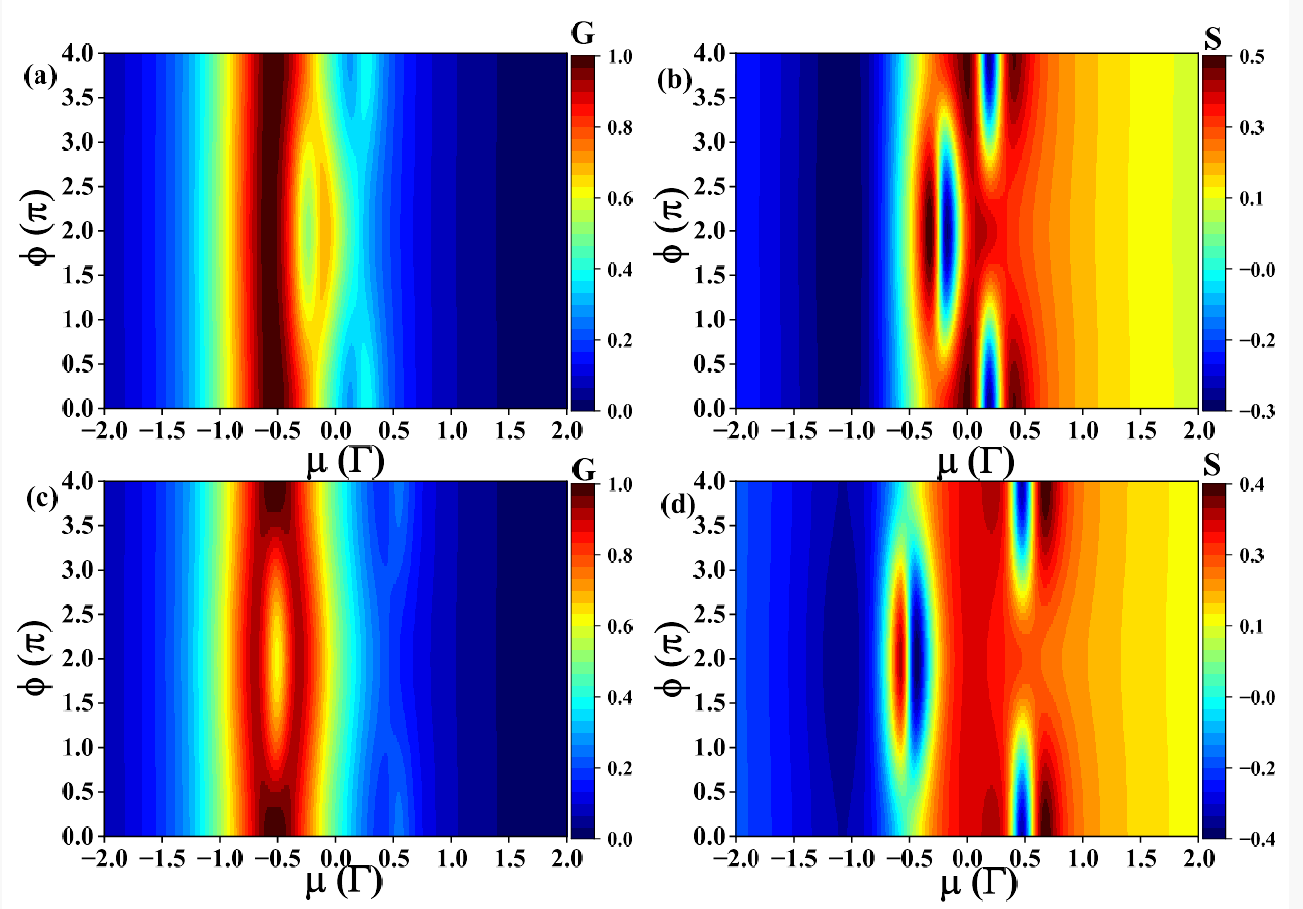}
	\caption{Contour plots of the conductance $G$ and Seebeck coefficient $S$ as functions of the chemical potential $\mu$ and magnetic flux phase $\phi$ in the QD-MZM model for different coupling energies between the two MZMs $t_{\text{M}}$. (a) Conductance and (b) Seebeck coefficient for $t_{\text{M}}=0.2\Gamma$. (c) Conductance and (d) Seebeck coefficient for $t_{\text{M}}=0.5\Gamma$. The QD energy level, temperature, and coupling between QD and MZM are fixed at $\varepsilon_d=-0.5\Gamma$, $k_BT=0.05\Gamma$, and $\lambda=0.1\Gamma$, respectively.}
	\label{Fig5}
\end{figure}

To examine how the phase-controlled interference affects thermoelectric transport, we examine the conductance $G$ and Seebeck coefficient $S$ as functions of the chemical potential $\mu$ and magnetic flux phase $\phi$ in the QD-MZM model, as shown in Fig. \ref{Fig5}.
For $t_{\text{M}}=0.2\Gamma$, Fig. \ref{Fig5}(a) exhibits a broad conductance ridge near $\mu\simeq-0.5\Gamma$ throughout the entire phase range, indicating that the position of the main QD resonance is nearly insensitive to the flux phase.
In contrast, the narrow interference structures near $\mu=\pm0.2\Gamma$ exhibit a pronounced phase dependence.
At $\phi=0$ and $4\pi$, the conductance suppression occurs near $\mu=0.2\Gamma$. As $\phi$ increases from $0$ to $2\pi$, the conductance suppression near $\mu=0.2\Gamma$ gradually weakens, whereas that near $\mu=-0.2\Gamma$ becomes more pronounced.
The broad QD resonance remains nearly unchanged. The corresponding Seebeck coefficient in Fig. \ref{Fig5}(b) exhibits a richer phase dependent evolution.
A pronounced negative thermopower region develops near positive chemical potentials at $\phi=0$ and $4\pi$, whereas a localized positive thermopower region emerges at negative chemical potentials around $\phi=2\pi$.
This evolution indicates that the magnetic flux modifies not only the transmission probability but also the relative weights of electron-like and hole-like thermoelectric contributions.

For $t_{\text{M}}=0.5\Gamma$, the characteristic interference structures shift to $\mu=\pm0.5\Gamma$, as shown in Figs. \ref{Fig5}(c) and (d).
The positive energy interference structure retains its pronounced phase dependence, whereas the negative-energy interference structure overlaps with the broad QD resonance.
Around $\phi=2\pi$, the negative energy antiresonance substantially suppresses the conductance at the center of the QD resonance, giving rise to a double-peak structure.
As $\phi$ further increases towards $4\pi$, the conductance at the resonance center gradually recovers. The corresponding Seebeck coefficient exhibits substantial changes in both the peak-dip structures and the distribution of positive and negative thermopower regions.
In particular, the overlap between the negative-energy interference structure and the QD resonance leads to a redistribution of transmission spectral weight around the Fermi level, resulting in a thermoelectric response distinct from that for $t_{\text{M}}=0.2\Gamma$.

The difference between these two cases primarily originates from the energy detuning between the QD level and the negative energy Majorana state.
For $t_{\text{M}}=0.2\Gamma$, the energy detuning allows the broad QD resonance and the narrow Majorana induced interference structure to remain distinguishable in the conductance spectrum.
For $t_{\text{M}}=0.5\Gamma$, the bare energy of the negative energy Majorana state coincides with the QD level, allowing the interference to directly reconstruct the main resonance.
Since the Seebeck coefficient is governed by the energy weighted asymmetry of the transmission spectrum within the thermal window, such interference induced spectral redistribution can substantially modify both the magnitude and sign of the thermoelectric response.
These results reveal that the energy detuning between the QD level and the Majorana hybridization energy governs the extent to which the interference modifies the main QD resonance, whereas the magnetic flux controls the interference line shape and the associated particle hole asymmetry.
While the conductance characterizes the enhancement and suppression of transmission, the Seebeck coefficient probes the redistribution of transmission spectral weight on either side of the Fermi level.
Both transport coefficients recover their initial profiles after a phase change of $4\pi$, consistent with the underlying interference term proportional to $\cos(\phi/2)$.

\subsection{QD Level Dependent Transport in Topological and Trivial Phases}
\begin{figure}[tb]
	\centering
	\includegraphics[width=0.45\textwidth]{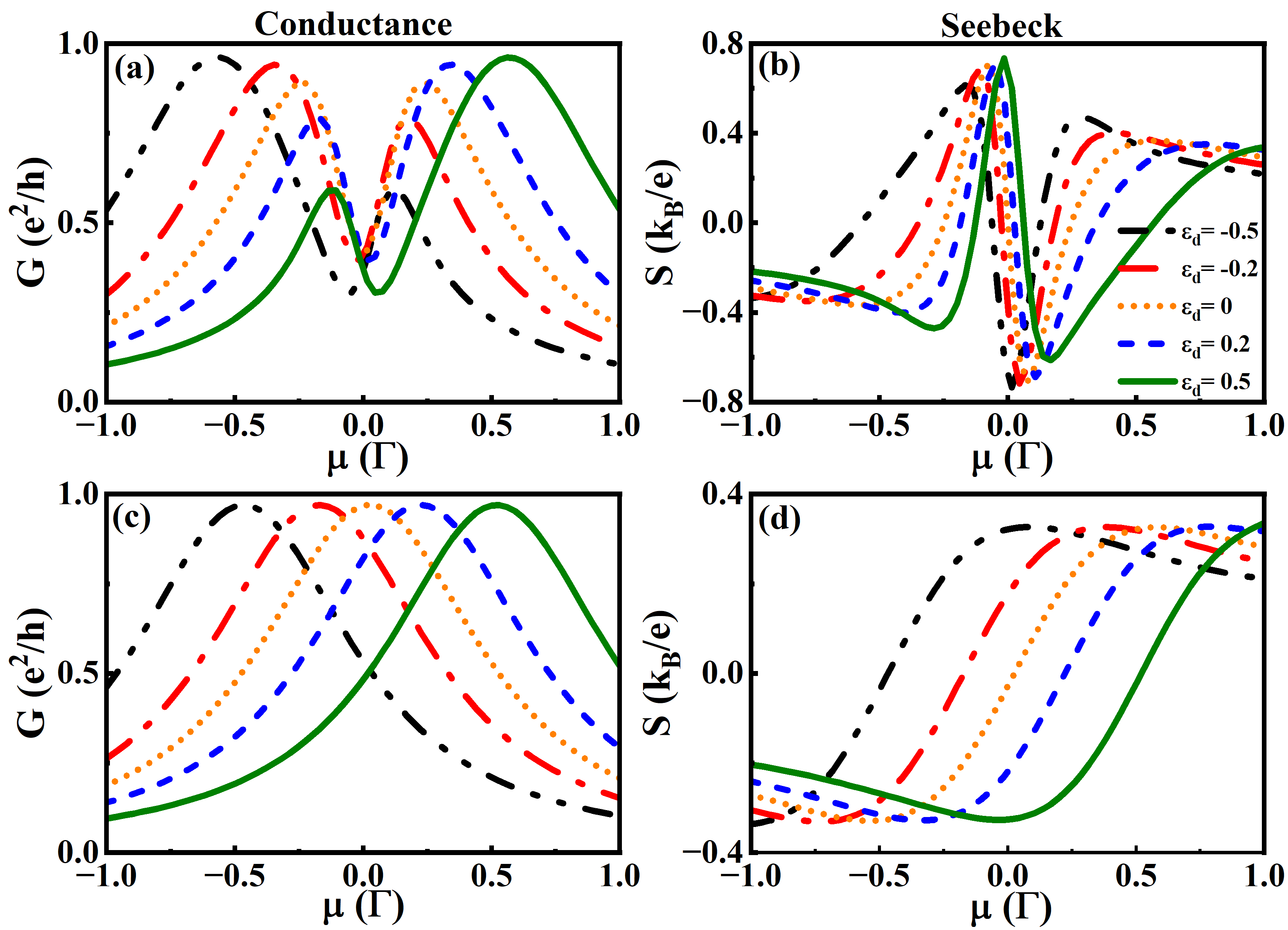}
	\caption{The conductance $G$ and Seebeck coefficient $S$ as functions of the chemical potential $\mu$ in the QD-KC model for different QD energy levels $\varepsilon_d$, with $k_BT=0.05\Gamma$, $N=20$ and $|t_d|=0.2\Gamma$. (a) Conductance and (b) Seebeck coefficient in the topologically nontrivial phase ($\mu_{\rm K}=0$). (c) Conductance and (d) Seebeck coefficient in the topologically trivial phase ($\mu_{\rm K}=3\Gamma$). The different curves correspond to $\varepsilon_d=-0.5\Gamma,-0.2\Gamma,0,0.2\Gamma,$ and $0.5\Gamma$.}
	\label{Fig6}
\end{figure}

Finally, we examine the effect of the QD energy level in the topologically nontrivial and trivial phases of the Kitaev chain.
Fig. \ref{Fig6} shows the conductance $G$ and Seebeck coefficient $S$ as functions of the chemical potential $\mu$ for different QD energy levels $\varepsilon_d$ in the QD-KC model, with $k_BT=0.05\Gamma$ and $|t_d|=0.2\Gamma$.

Figs. \ref{Fig6}(a) and (b) show the corresponding results in the topologically nontrivial phase ($\mu_{\rm K}=0$), with MZMs localized at the two ends of the Kitaev chain, while Figs. \ref{Fig6}(c) and (d) present those in the topologically trivial phase ($\mu_{\rm K}=3\Gamma$).

In the topologically nontrivial phase $(\mu_{\rm K}=0)$, Fig. \ref{Fig6}(a) shows that the main conductance resonances shift with $\varepsilon_d$, while a pronounced dip remains near $\mu=0$.
The resulting double peak structure is associated with the Majorana modes localized at the ends of the Kitaev chain.
Unlike the main resonant peak (its location follows the QD energy level), the low energy suppression (around $\mu=0$) due to the MZMs  persists as varying $\varepsilon_d$. 
The Seebeck coefficient $S$ (sometimes called thermopower) exhibits a stronger dependence on the QD level, as shown in Fig. \ref{Fig6}(b).
Drastic changes of thermopower concentrated near zero chemical potential remain, but the locations of zero $S$ and the magnitudes of $S$ vary with $\varepsilon_d$. 
Although the conductance retains a dip near zero $\mu$, the thermopower can change substantially, including a reversal of its sign. 
This difference arises because shifting the QD level modifies the background particle hole asymmetry without removing the MZMs. 
In particular, the sharp structures near $\mu=0$ show that the Majorana induced transmission feature remains relevant to thermoelectric transport even when the conventional resonance is shifted away from zero energy.

In the topologically trivial phase $(\mu_{\rm K}=3\Gamma)$, the conductance exhibits a single main resonant peak that follows the QD energy level. As shown in Fig. \ref{Fig6}(c), no additional low energy antiresonance appears. 
The corresponding Seebeck coefficient in Fig. \ref{Fig6}(d) varies smoothly, and its sign reversal shifts with the conductance resonance.
The negative and positive thermopower regions correspond to electron-like and hole-like dominance, respectively, as expected for conventional resonant transmission through the QD. 
The comparison between the two phases is particularly clear in the Seebeck response.
%
%
In the nontrivial phase, the MZMs induce a antiresonant dip for conductance. While the MZMs introduce an additional peak-dip structure for the Seebeck coefficient within the anitiresonan-dip region of conductance. 
%
These features provide complementary signatures of Majorana related transport in the present model. 
The additional peak-dip structure of the Seebeck coefficient in the nontrivial phase thus deliver more information beyond the conductance spectrum. 
%
%

\section{SUMMARY AND DISCUSSION}\label{SC4}
In this work, we have systematically investigated charge and thermoelectric transport through a QD coupled to two MZMs or a finite Kitaev chain using the nonequilibrium Green's function formalism.
By comparing the effective QD-MZM model with the microscopic QD-KC model, we have examined the effects of Majorana overlap, magnetic flux phase, and QD energy level on the conductance and Seebeck coefficient.

For vanishing coupling between the two MZMs, the coupling of the MZMs to the QD induces a pronounced conductance dip near zero energy.
As the chemical potential $\mu$ is swept across this dip, the Seebeck coefficient changes from an otherwise locally monotonic behavior to a nonmonotonic one, giving rise to additional peak–valley structures and sign reversals.
Shifting the QD energy level moves the conventional resonance, whereas the Majorana induced conductance dip and additional thermopower structures remain concentrated near zero energy, reflecting their distinct physical origins.
Notably, similar conductance dips can be accompanied by substantially different thermoelectric responses, indicating that the suppression of transmission alone does not determine the magnitude or sign of the Seebeck coefficient.

For finite coupling between the two MZMs, the overlap energy $t_{\text{M}}$ sets the characteristic energy scale of Fano interference, with interference structures emerging near $\mu=\pm t_{\text{M}}$.
The energy detuning between the QD level $\varepsilon_d$ and $-t_{\text{M}}$ governs the extent to which the interference modifies the main QD resonance.
The magnetic flux phase modulates the Fano line shapes through the interference term proportional to $\cos(\phi/2)$, leading to a characteristic $4\pi$ periodic modulation of both $G$ and $S$ and enabling control over the magnitude and sign of the thermoelectric response.

From a microscopic perspective, the additional thermopower structures may reflect a reconstruction of the discrete energy spectrum in the central region induced by MZM and QD hybridization, accompanied by a redistribution of the electron and hole spectral weights of the hybridized states.
While the conductance characterizes the overall transmission weight, the Seebeck coefficient probes the energy-weighted imbalance between electron-like and hole-like transmission contributions within the thermal window, thereby providing complementary insight into the underlying electronic structure.
Our calculations based on the Kitaev chain further show that these additional transport structures emerge in the topologically nontrivial phase but are absent in the trivial phase within the parameter regimes investigated.
Therefore, combined measurements of the conductance and Seebeck coefficient as functions of the chemical potential may provide complementary experimental evidence for the presence of MZMs.
These findings also establish a physical basis for flux-controlled thermoelectric transport in hybrid superconducting systems.

\begin{acknowledgments}
This work is supported by the National Key R\&D Program of China (Grants No. 2024YFA1409200 and No. 2022YFA1402802), CAS Project for Young Scientists in Basic Research under Grant No. YSBR-057. G. S. is supported in part by the NSFC (Grants No. 12534009 and No. 12447101), the Quantum Science and Technology-National Science and Technology Major Project (Grant No. 2024ZD0300500), and the Strategic Priority Research Program of Chinese Academy of Sciences (Grant No. XDB1270000).
\end{acknowledgments}

\appendix
\setcounter{figure}{0}
\renewcommand{\thefigure}{A\arabic{figure}}
\renewcommand{\thetable}{A\arabic{table}}
\section{Derivation of the Retarded Green's Function and self energy Terms} 
\label{AppendixA}
Eq. (\ref{Eq17}) has previously appeared in Ref. \cite{Zeng2016} without an explicit derivation. For completeness, we provide the equation of motion (EOM) derivation below.

We consider the retarded Green's function
\begin{equation}
G^r_{d,d^\dagger}(\omega)=\langle\langle d;d^\dagger\rangle\rangle_\omega,
\label{A0}
\end{equation}
for which the EOM is
\begin{equation}
	\omega\langle\langle A;B\rangle\rangle_\omega=\langle{A,B}\rangle+\langle\langle[A,H];B\rangle\rangle_\omega.
	\label{A1}
\end{equation}
The total Hamiltonian is
\begin{equation}
	H=H_{\text {QD}}+H_{\text {M}}+H_{\text {DM}}+H_{\text {T}}+H_{\text {leads}},
\end{equation}
with
\begin{align}
	H_{\text{QD}}&=\varepsilon_d d^\dagger d,\\
	H_{\text{M}}&=t_{\text{M}}\left(f^\dagger f-\frac{1}{2}\right),\\
	H_{\text{T}}&=\sum_{k\alpha}\left(v_{k\alpha}c_{k\alpha}^\dagger d+v_{k\alpha}^*d^\dagger c_{k\alpha}\right),\\
	H_{\text{leads}}&=\sum_{k\alpha}\varepsilon_{k\alpha}c_{k\alpha}^\dagger c_{k\alpha}.
\end{align}

In the fermionic representation of the Majorana operators, the coupling between QD and MZM reads
\begin{equation}
	H_{\text {DM}}=\eta_2^*d^\dagger f^\dagger+\eta_2fd+\eta_1^*d^\dagger f+\eta_1f^\dagger d,
\end{equation}
where
\begin{equation}
	\eta_1=\frac{\lambda_1+\lambda_2}{\sqrt{2}},\qquad\eta_2=\frac{\lambda_1-\lambda_2}{\sqrt{2}}.
\end{equation}

Using the fermionic anticommutation relations, we obtain
\begin{equation}
	[d,H]=\varepsilon_d d+\sum_{k\alpha}v_{k\alpha}^*c_{k\alpha}+\eta_1^*f+\eta_2^*f^\dagger.
\end{equation}
The EOM for the dot Green's function is therefore
\begin{align}
	(\omega-\varepsilon_d)\langle\langle d;d^\dagger\rangle\rangle_\omega=1&+\sum_{k\alpha}v_{k\alpha}^*\langle\langle c_{k\alpha};d^\dagger\rangle\rangle_\omega\nonumber\\
	&+\eta_1^*\langle\langle f;d^\dagger\rangle\rangle_\omega+\eta_2^*\langle\langle f^\dagger;d^\dagger\rangle\rangle_\omega .
	\label{A2}
\end{align}

The lead Green's function satisfies
\begin{equation}
	\langle\langle c_{k\alpha};d^\dagger\rangle\rangle_\omega=\frac{v_{k\alpha}}{\omega-\varepsilon_{k\alpha}}\langle\langle d;d^\dagger\rangle\rangle_\omega .
\end{equation}
Within the wide band approximation,
\begin{equation}
	\sum_{k\alpha}\frac{|v_{k\alpha}|^2}{\omega-\varepsilon_{k\alpha}+i0^+}=-\frac{i\Gamma}{2},
\end{equation}
where $\Gamma=\Gamma_{\text {L}}+\Gamma_{\text {R}}$. Eq. (\ref{A2}) thus becomes
\begin{equation}
	\left(\omega-\varepsilon_d+\frac{i\Gamma}{2}\right)\langle\langle d;d^\dagger\rangle\rangle_\omega=1+\eta_1^*\langle\langle f;d^\dagger\rangle\rangle_\omega+\eta_2^*\langle\langle f^\dagger;d^\dagger\rangle\rangle_\omega .
	\label{A3}
\end{equation}

The EOMs for the mixed Green's functions follow from
\begin{align}
	[f,H]&=t_{\text{M}}f+\eta_1d+\eta_2^*d^\dagger,\\
	[f^\dagger,H]&=-t_{\text{M}}f^\dagger-\eta_1^*d^\dagger+\eta_2d,
\end{align}
which gives
\begin{align}
	(\omega-t_{\text{M}})\langle\langle f;d^\dagger\rangle\rangle_\omega&=\eta_1\langle\langle d;d^\dagger\rangle\rangle_\omega+\eta_2^*\langle\langle d^\dagger;d^\dagger\rangle\rangle_\omega,
	\label{A4}\\
	(\omega+t_{\text{M}})\langle\langle f^\dagger;d^\dagger\rangle\rangle_\omega&=\eta_2\langle\langle d;d^\dagger\rangle\rangle_\omega-\eta_1^*\langle\langle d^\dagger;d^\dagger\rangle\rangle_\omega .
	\label{A5}
\end{align}

The anomalous Green's function $\langle\langle d^\dagger;d^\dagger\rangle\rangle_\omega$ must therefore be retained. From
\begin{equation}
	[d^\dagger,H]=-\varepsilon_d d^\dagger-\sum_{k\alpha}v_{k\alpha}c_{k\alpha}^\dagger-\eta_1f^\dagger-\eta_2f,
\end{equation}
one obtains, after integrating out the leads,
\begin{equation}
	\left(\omega+\varepsilon_d+\frac{i\Gamma}{2}\right)\langle\langle d^\dagger;d^\dagger\rangle\rangle_\omega=-\eta_2\langle\langle f;d^\dagger\rangle\rangle_\omega-\eta_1\langle\langle f^\dagger;d^\dagger\rangle\rangle_\omega .
	\label{A6}
\end{equation}

Solving Eqs. (\ref{A4}) and (\ref{A5}) gives
\begin{align}
	\langle\langle f;d^\dagger\rangle\rangle_\omega&=\frac{\eta_1}{\omega-t_{\text{M}}}\langle\langle d;d^\dagger\rangle\rangle_\omega+\frac{\eta_2^*}{\omega-t_{\text{M}}}\langle\langle d^\dagger;d^\dagger\rangle\rangle_\omega,\\
	\langle\langle f^\dagger;d^\dagger\rangle\rangle_\omega&=\frac{\eta_2}{\omega+t_{\text{M}}}\langle\langle d;d^\dagger\rangle\rangle_\omega-\frac{\eta_1^*}{\omega+t_{\text{M}}}\langle\langle d^\dagger;d^\dagger\rangle\rangle_\omega.
\end{align}

Substitution into Eq. (\ref{A3}) yields
\begin{equation}
	\left(\omega-\varepsilon_d+\frac{i\Gamma}{2}-A(\omega)\right)\langle\langle d;d^\dagger\rangle\rangle_\omega=1-M(\omega)\langle\langle d^\dagger;d^\dagger\rangle\rangle_\omega,
	\label{A7}
\end{equation}
where
\begin{equation}
	M(\omega)=\frac{|\eta_1|^2}{\omega-t_{\text{M}}}+\frac{|\eta_2|^2}{\omega+t_{\text{M}}}.
\end{equation}

Writing the Majorana couplings in terms of $\lambda_1$ and $\lambda_2$, and defining
\begin{equation}
	K=\frac{\omega}{\omega^2-t_{\text{M}}^2},
\end{equation}
we obtain
\begin{equation}
	A(\omega)=K\left[|\lambda_1|^2+|\lambda_2|^2+\frac{2t_{\text{M}}}{\omega}|\lambda_1||\lambda_2|\cos\left(\frac{\phi}{2}\right)\right].
	\label{A8}
\end{equation}

Similarly, Eq. (\ref{A6}) can be reduced to
\begin{equation}
	\left[\omega+\varepsilon_d+\frac{i\Gamma}{2}-A(-\omega)\right]\langle\langle d^\dagger;d^\dagger\rangle\rangle_\omega=-M'(\omega)\langle\langle d;d^\dagger\rangle\rangle_\omega .
	\label{A9}
\end{equation}
where $A(-\omega)=K\left(|\lambda_1|^2+|\lambda_2|^2-\frac{2t_{\text{M}}}{\omega}|\lambda_1||\lambda_2|\cos\frac{\phi}{2}\right)$.

Eliminating the anomalous Green's function between Eqs. (\ref{A7}) and (\ref{A9}), we arrive at the closed form
\begin{equation}
	G^r_{d,d^\dagger}(\omega)=\left[\omega-\varepsilon_d+\frac{i\Gamma}{2}-A(\omega)-B(\omega)\right]^{-1},
	\label{A10}
\end{equation}
with
{\footnotesize
	\begin{equation}
	B(\omega)=\frac{K^2\left[|\lambda_1|^4+|\lambda_2|^4-2|\lambda_1|^2|\lambda_2|^2\cos\phi\right]}{\omega+\varepsilon_d+\frac{i\Gamma}{2}-K\left[|\lambda_1|^2+|\lambda_2|^2-\frac{2t_{\text{M}}}{\omega}|\lambda_1||\lambda_2|\cos\left(\frac{\phi}{2}\right)\right]}.
	\label{A11}
\end{equation}
}

Eqs. (\ref{A8})-(\ref{A11}) reproduce Eq. (\ref{Eq17}) and make explicit the normal and anomalous self energy contributions generated by the coupling between the quantum dot and the Majorana sector.

\section{Derivation of the phase dependent Fano parameter}
\label{Appendix B}

To extract the phase dependence of the Fano asymmetry from Eq. (\ref{Eq17}), we introduce the compact notation
\begin{equation}
	\Lambda^2=|\lambda_1|^2+|\lambda_2|^2,\qquad\lambda_{12}=|\lambda_1||\lambda_2|,
	\label{B1}
\end{equation}
together with
\begin{equation}
	C_{\phi}=\cos\left(\frac{\phi}{2}\right),\qquad\cos\phi=2C_{\phi}^2-1.
	\label{B2}
\end{equation}
The two self energy contributions can then be written as
\begin{equation}
	A(\omega)=K\left(\Lambda^2+\frac{2t_{\text{M}}}{\omega}\lambda_{12}C_{\phi}\right),
	\label{B3}
\end{equation}
and
\begin{equation}
	B(\omega)=\frac{K^2\left(|\lambda_1|^4+|\lambda_2|^4-2\lambda_{12}^2\cos\phi\right)}{\omega+\varepsilon_d+\frac{i\Gamma}{2}-K\left(\Lambda^2-\frac{2t_{\text{M}}}{\omega}\lambda_{12}C_{\phi}\right)}.
	\label{B4}
\end{equation}

Using
\begin{equation}
	|\lambda_1|^4+|\lambda_2|^4=\Lambda^4-2\lambda_{12}^2,
\end{equation}
the numerator of Eq. (\ref{B4}) reduces to
\begin{equation}
	|\lambda_1|^4+|\lambda_2|^4-2\lambda_{12}^2\cos\phi=\Lambda^4-4\lambda_{12}^2C_{\phi}^2,
\end{equation}
so that
\begin{equation}
	B(\omega)=\frac{K^2\left(\Lambda^4-4\lambda_{12}^2C_{\phi}^2\right)}{\omega+\varepsilon_d+\frac{i\Gamma}{2}-K\Lambda^2+K\frac{2t_{\text{M}}}{\omega}\lambda_{12}C_{\phi}}.
	\label{B5}
\end{equation}

Writing the retarded Green's function as
\begin{equation}
	G^r(\omega)=\frac{1}{D(\omega)},
\end{equation}
with
\begin{equation}
	D(\omega)=\omega-\varepsilon_d+\frac{i\Gamma}{2}-A(\omega)-B(\omega),
	\label{B6}
\end{equation}
we define the renormalized level
\begin{equation}
	\tilde{\varepsilon}_d=\varepsilon_d+K\Lambda^2.
	\label{B7}
\end{equation}
Eq. (\ref{B6}) then becomes
\begin{equation}
	D(\omega)=\omega-\tilde{\varepsilon}_d+\frac{i\Gamma}{2} K\frac{2t_{\text{M}}}{\omega}\lambda_{12}C_{\phi}\frac{K^2(\Lambda^4-4\lambda_{12}^2C_{\phi}^2)}{\omega+\tilde{\varepsilon}_d+\frac{i\Gamma}{2}+K\frac{2t_{\text{M}}}{\omega}\lambda_{12}C_{\phi}}.
	\label{B8}
\end{equation}

For convenience, we introduce
\begin{equation}
	X=\omega-\tilde{\varepsilon}_d+\frac{i\Gamma}{2},\qquad Y=K\frac{2t_{\text{M}}}{\omega}\lambda_{12}C_{\phi},
	\qquad Z=\omega+\tilde{\varepsilon}_d+\frac{i\Gamma}{2}.
	\label{B9}
\end{equation}
The denominator can then be cast as
\begin{equation}
	D(\omega)=\frac{(X-Y)(Z+Y)-K^2(\Lambda^4-4\lambda_{12}^2C_{\phi}^2)}{Z+Y}.
	\label{B10}
\end{equation}
The numerator of Eq. (\ref{B10}) is
\begin{equation}
	\mathcal{N}(\omega)=XZ+Y(X-Z)-Y^2-K^2\Lambda^4+4K^2\lambda_{12}^2C_{\phi}^2.
	\label{B11}
\end{equation}

Using
\begin{equation}
	XZ=\omega^2-\tilde{\varepsilon}_d^2+i\omega\Gamma-\frac{\Gamma^2}{4},
\end{equation}
and
\begin{equation}
	Y(X-Z)=-\frac{4K\tilde{\varepsilon}_d t_{\text{M}}\lambda_{12}C_{\phi}}{\omega},
\end{equation}
we obtain
\begin{align}
	\mathcal{N}(\omega)=&\omega^2-\tilde{\varepsilon}_d^2+i\omega\Gamma-\frac{\Gamma^2}{4}-K^2\Lambda^4\nonumber\\
	&-\frac{4K\tilde{\varepsilon}_d t_{\text{M}}\lambda_{12}C_{\phi}}{\omega}+4K^2\lambda_{12}^2C_{\phi}^2\left(1-\frac{t_{\text{M}}^2}{\omega^2}\right).
	\label{B12}
\end{align}

We now consider the vicinity of the resonance, $\omega\simeq\tilde{\varepsilon}_d$, and write
\begin{equation}
	\omega=\tilde{\varepsilon}_d+\delta,\qquad |\delta|\ll |\tilde{\varepsilon}_d|.
	\label{B13}
\end{equation}

To first order in $\delta$,
\begin{align}
	\omega^2-\tilde{\varepsilon}_d^2&\simeq2\tilde{\varepsilon}_d(\omega-\tilde{\varepsilon}_d),\\
	\frac{1}{\omega}&\simeq\frac{1}{\tilde{\varepsilon}_d}-\frac{\omega-\tilde{\varepsilon}_d}{\tilde{\varepsilon}_d^2},\\
	\frac{1}{\omega^2}&\simeq\frac{1}{\tilde{\varepsilon}_d^2}-\frac{2(\omega-\tilde{\varepsilon}_d)}{\tilde{\varepsilon}_d^3}.
\end{align}

Retaining the leading terms relevant to the resonant line shape, Eq. (\ref{B12}) can be written as
\begin{equation}
	\mathcal{N}(\omega)\simeq g(\omega-\tilde{\varepsilon}_d)+i\omega\Gamma+\mathcal{C},
	\label{B14}
\end{equation}
where
\begin{equation}
	g=2\tilde{\varepsilon}_d+\frac{4Kt_{\text{M}}\lambda_{12}C_{\phi}}{\tilde{\varepsilon}_d},
	\label{B15}
\end{equation}
\begin{equation}
	\mathcal{C}=-\frac{\Gamma^2}{4}-K^2\Lambda^4-4Kt_{\text{M}}\lambda_{12}C_{\phi}+4K^2\lambda_{12}^2C_{\phi}^2\left(1-\frac{t_{\text{M}}^2}{\tilde{\varepsilon}_d^2}\right).
	\label{B16}
\end{equation}
Accordingly, the phase dependent shift of the resonance is
\begin{equation}
	\Delta_{\phi}=-\frac{\mathcal{C}}{g},
	\label{B17}
\end{equation}
or explicitly,
\begin{equation}
	\Delta_{\phi}=\frac{\frac{\Gamma^2}{4}+K^2\Lambda^4+4Kt_{\text{M}}\lambda_{12}C_{\phi}-4K^2\lambda_{12}^2C_{\phi}^2\left(1-\frac{t_{\text{M}}^2}{\tilde{\varepsilon}_d^2}\right)}{2\tilde{\varepsilon}_d+\frac{4Kt_{\text{M}}\lambda_{12}C_{\phi}}{\tilde{\varepsilon}_d}}.
	\label{B18}
\end{equation}
The retarded Green's function near resonance therefore takes the approximate form
\begin{equation}
	G^r(\omega)\simeq\frac{Z+Y}{g\left[\omega-\tilde{\varepsilon}_d-\Delta\right]+i\omega\Gamma}.
	\label{B19}
\end{equation}

The phase dependence responsible for the asymmetric line shape enters through
\begin{equation}
	Y=K\frac{2t_{\text{M}}}{\omega}\lambda_{12}\cos\left(\frac{\phi}{2}\right),
	\label{B20}
\end{equation}
whereas the broadening of the resonant channel is governed by $\Gamma$. The corresponding Fano asymmetry parameter may therefore be parametrized as
\begin{equation}
	q(\phi)=\frac{q_0\cos(\phi/2)}{1+\xi\cos(\phi/2)},
	\label{B21}
\end{equation}
with
\begin{equation}
	q_0=\frac{2Kt_{\text{M}}\lambda_{12}}{\tilde{\varepsilon}_d\sqrt{\Gamma}},\qquad \xi=\frac{2Kt_{\text{M}}\lambda_{12}}{\tilde{\varepsilon}_d^2}.
	\label{B22}
\end{equation}
For $|\xi|\ll1$, the leading phase dependence reduces to
\begin{equation}
	q(\phi)\propto\cos\left(\frac{\phi}{2}\right),
\end{equation}
showing that the magnetic phase directly controls the Fano asymmetry, while the denominator in Eq. (\ref{B21}) accounts for the leading phase dependent renormalization of the resonant contribution.


%

\end{document}